\documentclass[sigconf,nonacm]{acmart}
\usepackage{booktabs}
\usepackage{array}
\usepackage{multirow}
\usepackage{xspace}
\usepackage{listings}
\usepackage{subcaption}
\usepackage{tikz}
\usetikzlibrary{positioning,arrows.meta,fit,backgrounds,calc}
\definecolor{modfill}{HTML}{CDE2FB}
\definecolor{modline}{HTML}{256ABF}
\definecolor{supfill}{HTML}{F0EFEC}
\definecolor{supline}{HTML}{8A8A85}
\definecolor{inkmuted}{HTML}{5C5C58}

\newcommand{\lib}{\texttt{network-\allowbreak dismantling}\xspace}
\newcommand{\libversion}{0.2.0b2\xspace}
\newcommand{\nselectors}{57\xspace}

\newcommand{\nobjectives}{14\xspace}
\newcommand{\npapers}{44\xspace}
\newcommand{\nml}{10\xspace}
\newcommand{\ncore}{47\xspace}
\newcommand{\nlitselectors}{49\xspace}
\newcommand{\nlitpoints}{336\xspace}
\newcommand{\nlitpass}{324\xspace}
\newcommand{\nlitgaps}{12\xspace}
\newcommand{\nlitallmet}{41\xspace}
\newcommand{\nallpoints}{489\xspace}
\newcommand{\nallpass}{474\xspace}

\newcommand{\nexact}{18\xspace}
\newcommand{\ntests}{438\xspace}

\newcommand{\repourl}{\url{https://github.com/c0mm4nd/network-dismantling}}
\newcommand{\pypiurl}{\url{https://pypi.org/project/network-dismantling/}}

\lstdefinestyle{py}{
  language=Python,
  basicstyle=\ttfamily\footnotesize,
  keywordstyle=\bfseries,
  commentstyle=\itshape\color{gray},
  stringstyle=\color{teal!70!black},
  showstringspaces=false,
  columns=fullflexible,
  frame=tb,
  framesep=2pt,
  aboveskip=4pt,
  belowskip=4pt,
}
\newcommand{\rnets}{37\xspace}
\newcommand{\rmaxN}{16167\xspace}
\newcommand{\rerrors}{3\xspace}
\newcommand{\rdefmsr}{7.8\xspace}
\newcommand{\rdefcorehd}{12.7\xspace}
\newcommand{\rdefci}{15.6\xspace}
\newcommand{\rdefgndr}{21.2\xspace}

\newcommand{\rtaumatched}{0.51\xspace}
\newcommand{\rbcdev}{0.0\xspace}
\newcommand{\rfinderdev}{0.1\xspace}
\newcommand{\rmsdev}{5.4\xspace}
\newcommand{\rgnddev}{10.8\xspace}
\newcommand{\rgndrdev}{12.6\xspace}
\newcommand{\rmsrdev}{4.2\xspace}
\newcommand{\rcorehddev}{6.2\xspace}
\newcommand{\rcidev}{8.9\xspace}
\newcommand{\rgdmdev}{10.6\xspace}
\newcommand{\reidev}{24.3\xspace}
\newcommand{\reibetter}{70\xspace}
\newcommand{\rgndworse}{84\xspace}

\newcommand{\rgndfixdev}{3.6\xspace}
\newcommand{\rgndfixsigned}{1.0\xspace}
\newcommand{\rgndfixn}{37\xspace}
\newcommand{\rgndpowdev}{7.8\xspace}

\newcommand{\rgndrfixdev}{5.7\xspace}

\newcommand{\xnets}{25\xspace}
\newcommand{\xmethods}{20\xspace}
\newcommand{\xwinnersmean}{4.2\xspace}
\newcommand{\xwinnersmax}{6\xspace}
\newcommand{\xtaupairs}{0.90\xspace}
\newcommand{\xtaucore}{0.45\xspace}
\newcommand{\xtaulambda}{0.20\xspace}
\newcommand{\xcompleted}{75\xspace}
\newcommand{\xruns}{3800\xspace}

\newcommand{\xcd}{6.3\xspace}
\newcommand{\lnets}{11\xspace}

\newcommand{\ltaupairs}{0.90\xspace}
\newcommand{\ltaucore}{0.45\xspace}
\newcommand{\ltaulambda}{0.35\xspace}
\newcommand{\lminN}{6120\xspace}
\newcommand{\lmaxN}{16167\xspace}

\newcommand{\dnets}{14\xspace}

\newcommand{\dtaufive}{-0.22\xspace}
\newcommand{\dwinfive}{93\xspace}

\newcommand{\dtauten}{-0.09\xspace}
\newcommand{\dwinten}{86\xspace}
\newcommand{\dtadgsccten}{0.23\xspace}
\newcommand{\dtadsymten}{0.81\xspace}
\newcommand{\dmindgsccten}{0.63\xspace}
\newcommand{\dmindsymten}{0.13\xspace}
\newcommand{\dtautwentyfive}{-0.17\xspace}
\newcommand{\dwintwentyfive}{100\xspace}

\newcommand{\enets}{12\xspace}
\newcommand{\etaucore}{0.01\xspace}
\newcommand{\etaucycle}{-0.73\xspace}
\newcommand{\etaupairs}{0.99\xspace}

\newcommand{\sfinished}{14\xspace}
\newcommand{\smethods}{20\xspace}
\newcommand{\sunder}{9\xspace}

\title[A Unified Framework for Network Dismantling]{A Unified Framework for Node, Edge, Directed and Spatial Network Dismantling}

\author{Qian'ang Mao}
\affiliation{%
  \institution{Nanjing University}
  \city{Nanjing}
  \country{China}}
\email{me@c0mm4nd.com}

\begin{abstract}
Which method dismantles a network best? The answer depends on what ``dismantling'' means. Over two decades the problem has split into variants that cut vertices or edges, break directed reachability, remove spatial regions or collapse $k$-cores, each with its own objective and way of scoring a removal. Comparisons, however, have converged on one common denominator: vertex removal on undirected graphs scored by the largest connected component (LCC). Their conclusions also depend on how faithfully each method is implemented.
We present \lib, a unified Python framework in which the objective is a module in its own right. Every experiment is composed of a selector, a removal operator and evaluators, so \nselectors methods from \npapers papers across \nobjectives objective families share one interface and can be scored under any compatible objective. Each implementation is checked against the numbers reported in its paper, and \nlitpass of \nlitpoints measurements are matched within one-sided tolerances. On \rnets networks from a recent review, deterministic methods agree with the reference results to a median deviation of at most \rfinderdev\%.
Using the framework, we show that conclusions change with the objective. A method designed for the 2-core ranks near the bottom by LCC but at the top on its own objective. On \dnets directed networks, scoring the symmetrized graph, as undirected benchmarks do, inverts the ranking of directed methods. For edge removal, the LCC and cycle-rank rankings are anti-correlated. Even small implementation differences reorder per-network rankings, and a single mismatched size threshold can double the apparent difference between two implementations of the same method. A comparison of dismantling methods is only as meaningful as the objective it measures and the implementations it runs.

\end{abstract}

\keywords{network dismantling, network robustness, critical node detection, open-source software, validation, benchmark}

\begin{document}
\maketitle

\section{Introduction}
\label{sec:intro}

Suppose you must decide which few stations to protect in a power grid, which accounts to suspend in a directed retweet network, or which road segments to reinforce in a city. Each question asks which small set of elements, once removed, would do the most damage. This is \emph{network dismantling} (ND). Networked systems that tolerate random failures can fragment quickly under targeted removal~\cite{Albert2000,Holme2002}, and ND turns this vulnerability into an optimization problem with applications from immunization to infrastructure protection~\cite{Artime2024ND13}. The problem is NP-hard even in its basic form~\cite{Braunstein2016}, so two decades of work have produced a long line of approximations: centrality heuristics~\cite{Holme2002}, collective influence~\cite{Morone2015}, decycling and message passing~\cite{Braunstein2016,Zdeborova2016}, spectral partitioning~\cite{Ren2019} and, most recently, learned policies~\cite{Fan2020,Grassia2021,Tian2026}. A practitioner who turns to this literature finds dozens of methods, and each of them is shown to be better than its predecessors.

Better at what, though? As the field grew, the question itself split apart. The power grid calls for cutting vertices, but other applications cut edges~\cite{Girvan2002,Peng2024,Chen2023ND66}. The retweet network is directed, so what matters is its strongly connected core~\cite{Liu2026,Paudel2018ND46}. Damage to a city is spatial, and comes in regions rather than single nodes~\cite{Wang2021,Deng2019,Shen2026}. Other studies aim to collapse a $k$-core~\cite{Zhang2017ND1,Schmidt2019ND4}, contain a spreading process~\cite{Tong2010} or force traffic onto a protected path~\cite{Miller2023ND65}. Each variant brings its own objective, stopping rule and way of summarizing a removal curve, so two papers can both report a ``dismantling area'' while measuring different things. The methods are also released in very different forms, from C and C++ programs to Cython extensions built against TensorFlow~1~\cite{Fan2020} and PyTorch models, and many have no public code at all.

Comparison has therefore gravitated to a common denominator: remove vertices from an undirected graph and score the result by its largest connected component (LCC)~\cite{Wandelt2018ND14,Artime2024ND13}. Recent benchmarks have made this comparison far more extensive. NetBreaker~\cite{NetBreaker2026} evaluates 30 methods on 185 networks, and Hu et al.~\cite{Hu2026Topology} expose 22 methods behind a single call. A common denominator is useful, but it quietly changes the question for every method that was built to answer a different one. Its verdict also depends on details that are easy to overlook: whether each implementation behaves like the one its authors evaluated, and whether settings such as size thresholds match.

These are not abstract concerns, and the experiments in this paper make them concrete. A method designed to collapse the 2-core ranks 17th of 21 by LCC, yet second on the objective it was designed for. On directed networks, the second-best method at breaking strong connectivity falls to last place once the networks are symmetrized, as an undirected benchmark would do. And when we compared our own implementations with reference results, a single mismatched size threshold doubled the apparent difference between two implementations of the same method. None of this says that a particular method is good or bad. It says that a comparison is only as meaningful as the objective it measures and the implementations it runs.

We built \lib to make those two choices explicit. It is a unified, open-source Python framework in which the objective is a module in its own right. Every experiment is composed of a selector that chooses elements, a removal operator that applies them and evaluators that score the result, in the spirit of scikit-learn~\cite{sklearn2011} and graph libraries such as Karate Club~\cite{KarateClub2020}. Methods from all the variants above run on NetworkX~\cite{NetworkX2008} graphs in one Python environment, each is evaluated under the objective and protocol of its source paper, and each implementation is checked against the numbers that paper reports. Our contributions are threefold:
\begin{enumerate}
  \item \textbf{A unified framework for network dismantling} (\S\ref{sec:problem}, \S\ref{sec:design}). \nselectors selectors from \npapers papers, spanning vertex and edge removal, directed and spatial networks and \nobjectives objective families, share one modular interface. Its evaluation layer computes the summary statistics that the source papers report, and learned methods run offline with bundled or released weights.
  \item \textbf{Validation against published results} (\S\ref{sec:validation}, \S\ref{sec:replication}). \nlitpass of \nlitpoints reported measurements across \nlitselectors selectors are matched within one-sided tolerances, and each remaining difference is documented. Against the reference results of Artime et al.~\cite{Artime2024ND13} on \rnets networks, deterministic methods agree to a median deviation of at most \rfinderdev\%, and most others agree within a few percent once size thresholds are matched.
  \item \textbf{Evidence that conclusions depend on the objective} (\S\ref{sec:study}). Across vertex removal on \xnets networks at four budgets, \dnets directed networks and edge removal on \enets networks, the ranking of methods changes with the objective, the budget and the edge direction.
\end{enumerate}

\noindent The framework is available at \repourl\ under the MIT license and on PyPI at \pypiurl.

\section{Problem Variants and Objectives}
\label{sec:problem}

Let $G=(V,E)$ be a graph with $N=|V|$ vertices. A \emph{selector} returns a set or an ordered sequence $S$ of elements, either vertices $S\subseteq V$ or edges $S\subseteq E$. An \emph{operator} applies the removal and yields the residual graph $G\setminus S$. The canonical ND problem fixes a fragmentation threshold $\theta\in(0,1)$ and seeks
\begin{equation}
  S^\ast = \arg\min_{S\subseteq V} |S| \quad\text{s.t.}\quad \frac{|\mathrm{LCC}(G\setminus S)|}{N}\le\theta,
  \label{eq:nd}
\end{equation}
or, dually, minimizes $|\mathrm{LCC}(G\setminus S)|$ under a budget $|S|\le k$ or a cost budget $\sum_{x\in S}c_x\le B$~\cite{Braunstein2016,Ren2019}. Equation~\eqref{eq:nd} is the formulation used by recent benchmarks~\cite{NetBreaker2026,Hu2026Topology}. The source papers of many methods, however, optimize something else. The catalog in Table~\ref{tab:catalog} groups the \nselectors selectors of \lib by the objective of their source paper:

\begin{itemize}
  \item \textbf{Connectivity}: the LCC, the second-largest component, or the number of connected pairs $\sum_{C}\binom{|C|}{2}$ over the components $C$ of $G\setminus S$. The pair count is the objective of critical node detection and of SHEAR~\cite{Chen2023ND66}.
  \item \textbf{Directed reachability}: the largest strongly connected component for TAD~\cite{Liu2026} and the number of mutually reachable pairs for StrongPairGreedy~\cite{Paudel2018ND46}. Symmetrizing a directed graph changes both quantities.
  \item \textbf{Cohesive subgraphs}: the vertices left in the $k$-core~\cite{Zhang2017ND1,Schmidt2019ND4,Zhu2018ND49,Medya2020ND50} or $k$-truss~\cite{Zhang2020ND5}, and the cuts needed to leave a forest~\cite{Peng2024}.
  \item \textbf{Whole-sequence robustness}: Schneider's $R=\frac{1}{N}\sum_{q=1}^{N}s(q)$, where $s(q)$ is the LCC fraction after $q$ removals~\cite{Schneider2011}. MHRL and AMH optimize complete permutations for $R$~\cite{Wu2025MHRL}.
  \item \textbf{Spreading and flow}: the spectral radius as an epidemic threshold proxy~\cite{Tong2010}, percolation thresholds for immunization~\cite{Cohen2003,Clusella2016}, and information flow measured by diffusion entropy or random walks~\cite{Ghavasieh2023,Wu2025DNE}.
  \item \textbf{Distance and routing}: pairs within $h$ hops~\cite{Salemi2022ND18} and the edge cuts that make a chosen path the unique shortest path~\cite{Miller2023ND65}.
  \item \textbf{Spatial and multiplex damage}: circular regions with cost budgets~\cite{Wang2021,Deng2019,Shen2026}, grid tiles crossed by edges~\cite{Blagojevi2025ND12}, and the largest mutually connected component of a multiplex~\cite{Osat2017ND2}.
\end{itemize}

\begin{table*}[t]
\caption{Selectors grouped by the objective of their source paper. Superscripts: E = edge removal (otherwise vertices), D = directed graphs, S = spatial (coordinates), L = requires the optional learning tier (PyTorch). BruteForce is an exact search baseline without a source paper.}
\label{tab:catalog}
\small
\begin{tabular}{@{}l r p{0.70\textwidth}@{}}
\toprule
Objective family & \# & Selectors \\
\midrule
Connectivity (LCC) & 31 & APTA~\cite{Tian2017}, AdaptiveBetweenness~\cite{Holme2002}, AdaptiveDegree~\cite{Holme2002}, Betweenness~\cite{Holme2002}, BruteForce, CEP$^{\mathrm{E}}$~\cite{Wu2026}, CIDR~\cite{Zhu2018ND3}, CollectiveInfluence~\cite{Morone2015}, CommunityBridge~\cite{Musciotto2023ND9}, CoreGDM$^{\mathrm{L}}$~\cite{Grassia2023ND21}, CoreHD~\cite{Zdeborova2016}, DCRS$^{\mathrm{L}}$~\cite{Zhang2023ND7}, Degree~\cite{Holme2002}, DisintegrationCircleModel$^{\mathrm{S}}$~\cite{Deng2019}, DomiRank~\cite{Engsig2024ND10}, FINDER$^{\mathrm{L}}$~\cite{Fan2020}, FitnessCentrality~\cite{Servedio2025ND11}, GASC\_BA$^{\mathrm{L}}$~\cite{Hong2025}, GASC\_CM$^{\mathrm{L}}$~\cite{Hong2025}, GA\_SNDHC$^{\mathrm{S}}$~\cite{Shen2026}, GDM$^{\mathrm{L}}$~\cite{Grassia2021}, GND~\cite{Ren2019}, GirvanNewman$^{\mathrm{E}}$~\cite{Girvan2002}, LGD\_NA~\cite{Adler2026}, LaplacianEdgeDismantling$^{\mathrm{E}}$~\cite{Osat2023ND8}, MIND$^{\mathrm{L}}$~\cite{Tian2026}, MinSum~\cite{Braunstein2016}, NIRM$^{\mathrm{L}}$~\cite{Zhang2022ND6}, RegionCentralityRSD$^{\mathrm{S}}$~\cite{Wang2021}, RegionCentralityRSE$^{\mathrm{S}}$~\cite{Wang2021}, SPR$^{\mathrm{L}}$~\cite{Zhou2026ND29} \\
Strong connectivity (GSCC) & 1 & TAD$^{\mathrm{D}}$~\cite{Liu2026} \\
Mutually reachable pairs & 1 & StrongPairGreedy$^{\mathrm{D}}$~\cite{Paudel2018ND46} \\
Pair connectivity & 1 & SHEAR$^{\mathrm{E,L}}$~\cite{Chen2023ND66} \\
Schneider robustness $R$ & 2 & AMH~\cite{Wu2025MHRL}, MHRL~\cite{Wu2025MHRL} \\
Percolation / immunization & 2 & AcquaintanceImmunization~\cite{Cohen2003}, ExplosiveImmunization~\cite{Clusella2016} \\
$k$-core collapse & 6 & BPDH$^{\mathrm{E}}$~\cite{Peng2024}, BPDHAccurate$^{\mathrm{E}}$~\cite{Peng2024}, CollapsedCore~\cite{Zhang2017ND1}, GreedyCoreCut$^{\mathrm{E}}$~\cite{Zhu2018ND49}, ShapleyCoreCut$^{\mathrm{E}}$~\cite{Medya2020ND50}, WeakNeighbor~\cite{Schmidt2019ND4} \\
$k$-truss collapse & 1 & CollapsedTruss~\cite{Zhang2020ND5} \\
Pairs within $h$ hops & 1 & DistanceCriticalNodes~\cite{Salemi2022ND18} \\
Mutual (multiplex) component & 1 & MultiplexHDA~\cite{Osat2017ND2} \\
Spectral radius & 1 & NetShield~\cite{Tong2010} \\
Information flow & 4 & DNE$^{\mathrm{D}}$~\cite{Wu2025DNE}, DNE\_MF$^{\mathrm{D}}$~\cite{Wu2025DNE}, EntanglementCentrality~\cite{Ghavasieh2023}, MultiscaleEntanglementCentrality~\cite{Ghavasieh2023} \\
Protected shortest path & 4 & EigenScoreCut$^{\mathrm{E}}$~\cite{Miller2023ND65}, NaiveEdgeCut$^{\mathrm{E}}$~\cite{Miller2023ND65}, PathAttackGreedy$^{\mathrm{E}}$~\cite{Miller2023ND65}, PathAttackLP$^{\mathrm{E}}$~\cite{Miller2023ND65} \\
Spatial tile damage & 1 & TileDamage$^{\mathrm{E}}$~\cite{Blagojevi2025ND12} \\
\bottomrule
\end{tabular}
\end{table*}

\paragraph{Summary statistics are part of the objective.} Even within the connectivity family, papers summarize a removal curve differently. LCC areas can be computed with left sums, trapezoids or Simpson's rule. They can be stopped at the first prefix below 10\% of $N$ or carried through the full order, and normalized by the original or the remaining size~\cite{Adler2026,Tian2026}. TAD averages GSCC sizes \emph{before} each cut~\cite{Liu2026}, whereas $R$ averages sizes \emph{after} each cut. Fixed-budget and threshold formulations also differ. A method that jointly optimizes a set, such as GND or MinSum, need not produce good prefixes, so the prefix of its order can be worse than a fresh run at that budget. \lib therefore treats the stopping rule, the integration rule and the denominator as explicit parameters of the evaluation (\S\ref{sec:eval}), and every benchmark uses the convention of its source paper.

\section{Framework Design}
\label{sec:design}

\lib is a pure Python package built on NetworkX~\cite{NetworkX2008}, NumPy and SciPy, with optional PyTorch and PyTorch Geometric~\cite{PyG2019} for learned methods.

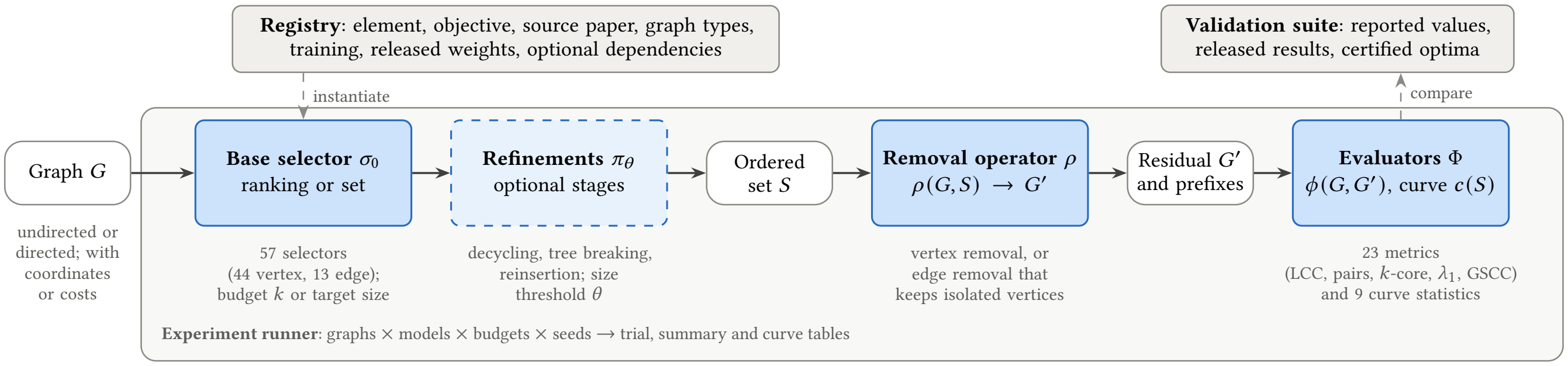
\begin{figure*}[t]
  \centering
  \resizebox{\textwidth}{!}{% Framework architecture (TikZ). Modules: light blue; data: white; supporting components: gray.
\begin{tikzpicture}[
  font=\footnotesize,
  >={Stealth[length=5pt]},
  module/.style={draw=modline, fill=modfill, rounded corners=3pt, line width=0.6pt,
                 minimum height=1.25cm, text width=2.35cm, align=center, inner sep=3pt},
  data/.style={draw=supline, fill=white, rounded corners=6pt, line width=0.5pt,
               minimum height=0.75cm, text width=1.35cm, align=center, inner sep=2pt},
  support/.style={draw=supline, fill=supfill, rounded corners=3pt, line width=0.5pt,
                  align=center, inner sep=4pt},
  swap/.style={font=\scriptsize, text=inkmuted, align=center, text width=3.2cm},
  flow/.style={->, line width=0.7pt, draw=black!75},
  aux/.style={->, line width=0.5pt, draw=supline, dashed},
]
% Main pipeline
\node[data] (G) {Graph $G$};
\node[module, right=0.75cm of G] (sel) {\textbf{Base selector} $\sigma_0$\\[1pt]ranking or set};
\node[module, right=0.45cm of sel, fill=modfill!45, dashed] (ref2) {\textbf{Refinements} $\pi_\theta$\\[1pt]optional stages};
\node[data, right=0.45cm of ref2] (S) {Ordered set $S$};
\node[module, right=0.45cm of S] (op) {\textbf{Removal operator} $\rho$\\[1pt]$\rho(G,S)\to G'$};
\node[data, right=0.45cm of op] (Gp) {Residual $G'$\\and prefixes};
\node[module, right=0.45cm of Gp] (ev) {\textbf{Evaluators} $\Phi$\\[1pt]$\phi(G,G')$, curve $c(S)$};
\draw[flow] (G) -- (sel);
\draw[flow] (sel) -- (ref2);
\draw[flow] (ref2) -- (S);
\draw[flow] (S) -- (op);
\draw[flow] (op) -- (Gp);
\draw[flow] (Gp) -- (ev);

% What can be swapped in each module
\node[swap, below=0.12cm of G, text width=1.45cm] {undirected or\\directed; with\\coordinates\\or costs};
\node[swap, below=0.12cm of sel] (sw1) {57 selectors\\(44 vertex, 13 edge);\\budget $k$ or target size};
\node[swap, below=0.12cm of ref2] (swr) {decycling, tree breaking,\\reinsertion; size\\threshold $\theta$};
\node[swap, below=0.12cm of op] (sw2) {vertex removal, or\\edge removal that\\keeps isolated vertices};
\node[swap, below=0.12cm of ev] (sw3) {23 metrics\\(LCC, pairs, $k$-core, $\lambda_1$, GSCC)\\and 9 curve statistics};

% Registry above the selector
\node[support, above=0.55cm of sel, text width=6.2cm, xshift=2.4cm] (reg)
  {\textbf{Registry}: element, objective, source paper, graph types,\\training, released weights, optional dependencies};
\draw[aux] (reg.south -| sel.north) -- node[right, font=\scriptsize, text=inkmuted] {instantiate} (sel.north);

% Reference values above the evaluators
\node[support, above=0.55cm of ev, text width=3.9cm, xshift=-0.75cm] (ref)
  {\textbf{Validation suite}: reported values,\\released results, certified optima};
\draw[aux] (ev.north) -- node[right, font=\scriptsize, text=inkmuted] {compare} (ref.south -| ev.north);

% Experiment runner around the pipeline
\begin{scope}[on background layer]
  \node[draw=supline, fill=supfill!45, rounded corners=5pt, line width=0.5pt,
        fit=(sel) (ref2) (op) (ev) (sw1) (swr) (sw2) (sw3), inner xsep=6pt, inner ysep=5pt, yshift=-6pt, minimum height=3.0cm,
        label={[font=\scriptsize, text=inkmuted, anchor=south west, xshift=4pt, yshift=3pt]south west:
               \textbf{Experiment runner}: graphs $\times$ models $\times$ budgets $\times$ seeds $\to$ trial, summary and curve tables}] (run) {};
\end{scope}
\end{tikzpicture}}
  \caption{Architecture of \lib. A base selector and optional refinement stages (decycling, tree breaking, reinsertion) choose an ordered set $S$, a removal operator produces the residual graph $G'$ and its prefixes, and evaluators compute metrics and removal-curve statistics. Each blue module can be replaced independently; the text below a module lists what it can be. A registry instantiates selectors from their metadata, an experiment runner crosses graphs, models, budgets and seeds, and the validation suite compares outputs with reported values (\S\ref{sec:validation}).}
  \label{fig:arch}
\end{figure*}

\paragraph{A modular abstraction.} The framework decomposes every dismantling experiment into three interchangeable modules (Figure~\ref{fig:arch}). A dismantling model is a pair $M=(\sigma,\rho)$, scored by a set of evaluators $\Phi$:
\begin{equation}
\begin{gathered}
  S=\sigma(G,k),\qquad G'=\rho(G,S),\\
  \phi(G,G')\ \text{and}\ c_\phi(S)=\bigl(\phi(G,\rho(G,S_{1:i}))\bigr)_{i=0}^{|S|}\quad\text{for}\ \phi\in\Phi.
\end{gathered}
\label{eq:modules}
\end{equation}
The \emph{selector} $\sigma=\pi_\theta\circ\sigma_0$ returns an ordered set $S$ of vertices or edges within a budget $k$; a threshold variant returns the smallest set that reaches a target size instead. Its base stage $\sigma_0$ produces a ranking or a set, and the optional refinement stages $\pi_\theta$ post-process it under an explicit size threshold $\theta$ (\S\ref{sec:stages}). The \emph{removal operator} $\rho$ applies $S$ to a copy of $G$. Each \emph{evaluator} $\phi$ measures the residual graph $G'$, and the removal curve $c_\phi$ evaluates it on every prefix $S_{1:i}$, from which areas, thresholds and robustness scores are computed. Each problem variant of \S\ref{sec:problem} is obtained by choosing these modules, not by writing a new pipeline (Table~\ref{tab:compose}). For example, edge dismantling replaces $\rho$, directed dismantling replaces $\Phi$, and spatial dismantling replaces $\sigma$ with a selector over coordinates. The rest of the pipeline is unchanged.

\begin{table*}[t]
\caption{Problem variants as compositions of modules. Bold marks the module that differs from plain vertex dismantling; all other modules are shared.}
\label{tab:compose}
\small
\begin{tabular}{@{}llll@{}}
\toprule
Variant & Selector $\sigma$ & Removal operator $\rho$ & Evaluators $\Phi$ \\
\midrule
Vertex dismantling & vertex ranking or set & vertex removal & LCC, connected pairs, curve areas \\
Edge dismantling & edge selector & \textbf{edge removal} & LCC, connected pairs, cycle rank \\
Directed networks & directed selector & vertex removal & \textbf{GSCC, mutually reachable pairs} \\
Spatial regions & \textbf{regions over coordinates} & vertex removal & LCC \\
Cohesive subgraphs & core or truss selector & vertex or edge removal & \textbf{$k$-core and $k$-truss size} \\
Threshold question & \textbf{threshold variant} & vertex removal & removals to reach the target \\
Whole-sequence robustness & full removal order & vertex removal & \textbf{Schneider $R$, trophic GSCC area} \\
Unequal costs & cost-aware selector & vertex removal & \textbf{curve over the cost axis} \\
\bottomrule
\end{tabular}
\end{table*}

\paragraph{Multi-stage methods.}
\label{sec:stages}
Many dismantling methods are pipelines rather than single scores. The framework therefore implements their recurring stages once and composes them. \emph{Decycling} removes vertices until the 2-core is empty~\cite{Zdeborova2016,Braunstein2016}. \emph{Tree breaking} repeatedly cuts the centroid of the largest remaining tree. \emph{Reinsertion} greedily restores removed vertices whose return keeps every component within the size limit, restoring the cheapest merges first. CoreHD, MinSum and CoreGDM share the tree-breaking stage, MinSum finishes unresolved cycles with CoreHD's decycling stage, and the generic reinsertion stage can follow any base ranking. When a paper defines its own refinement, the framework keeps the paper's rule instead of the generic one, for example GND's cost-ordered reinsertion~\cite{Ren2019} and CIDR's batched reinsertion~\cite{Zhu2018ND3}. Three design rules govern these stages. First, every stage takes its size threshold $\theta$ as an explicit parameter, either relative to $N$ or absolute as in MinSum's paper, because \S\ref{sec:replication} shows that a mismatched threshold alone can double the apparent difference between two implementations. Second, the generic reinsertion stage and GND's change membership but not order: the vertices that remain keep their relative order from the base stage, so curves of refined and unrefined sets are comparable. CIDR's paper defines its own reinsertion order, and the framework follows it, which is why CIDR and collective influence can select the same set in different orders (\S\ref{sec:xobj}). Third, the raw output of $\sigma_0$ and the refined set are evaluated separately, and refinements used only for benchmarking, such as adjacent-swap reordering, stay outside the selectors altogether.

\paragraph{Extensibility.} Because the modules communicate only through $S$ and $G'$, each new component combines with all existing ones. A new method implements a base selector, reuses the existing refinement stages if it needs them, and immediately gains every evaluator, every curve statistic and the experiment runner, and it joins the validation suite once its reference values are supplied. A new objective implements an evaluator and can immediately score all \nselectors selectors. The framework therefore supports up to $57\times23$ selector--metric combinations, more with the 9 curve statistics, from $57+23$ components rather than from one implementation per combination. The cross-objective studies of \S\ref{sec:study} rely on exactly this property, since they score the same removal set with several evaluators.

The design follows six principles.

\paragraph{P1: Separation of concerns.} Selection, removal and evaluation are separate modules (Eq.~\eqref{eq:modules}), so none of them makes assumptions about the others. Vertex removal deletes incident edges as well. Edge removal keeps isolated vertices, so vertex counts stay comparable across the two. The model infers the operator from the kind of element the selector returns and rejects a conflicting operator before any computation. The input graph is never modified.

\paragraph{P2: One interface, explicit budgets.} Every selector answers the same question: which $k$ elements to remove. Budgets are validated uniformly before any training, model loading or search. They must be non-negative integers and are never rounded. Some source papers instead ask a threshold question, namely how many elements are needed to reach a target component size, or return a set of regions under a cost limit. For these methods the framework offers a separate entry point that follows the paper's protocol, so a threshold question and a budget question cannot be confused.

\paragraph{P3: Discoverable metadata.} A registry records, for each selector, the removed element, the objective, the source paper, the supported graph types (directed, weighted), whether it is adaptive, whether it needs training or accepts released weights, and its optional dependencies. The metadata can be queried without loading model code, for example to find all edge selectors with pretrained weights on an installation without PyTorch. User-defined selectors can join the catalog without modifying the package.

\paragraph{P4: Objective-aware evaluation.}
\label{sec:eval}
The evaluation layer provides the measures used in the literature. For undirected graphs these are the largest and second-largest components, pair connectivity, global efficiency, spectral radius, cycle rank and $k$-core and $k$-truss sizes. For directed graphs they are the largest strongly and weakly connected components and the numbers of mutually reachable and reachable pairs. Each measure links to its definition in the source paper. A removal curve records component sizes and pair counts after every prefix of a removal order. Undirected curves use reverse union-find, so a complete curve costs about as much as a single evaluation. The curves expose the summary statistics of the source papers directly. These are the LCC area under left, trapezoid or Simpson integration with a strict 10\% stop~\cite{Adler2026,Tian2026}, Schneider's $R$~\cite{Schneider2011}, the trophic GSCC area~\cite{Liu2026}, the pair-connectivity area for edge orders~\cite{Chen2023ND66}, the number of removals to reach a threshold under inclusive or strict comparison, and critical fractions. When removal costs are unequal, the horizontal axis becomes the fraction of the total cost spent.

\paragraph{P5: Optional dependencies in tiers.} The core installation provides \ncore selectors and depends only on NetworkX, NumPy and SciPy. An optional learning tier adds the remaining \nml learned selectors: MIND, SHEAR, SPR, GDM, CoreGDM, FINDER, NIRM, DCRS and the two GASC variants. The package ships the MIND policy~\cite{Tian2026} and six SHEAR models and runs them offline. GDM, CoreGDM, FINDER and NIRM accept the authors' released weights. Training and model loading are timed separately from selection.

\paragraph{P6: Experiments as data.} An experiment runner crosses graphs, models, budgets and seeds. Each trial receives a fresh copy of the graph and a freshly constructed model for its seed. The runner returns per-trial, summary and curve tables for analysis. Undefined quantities are left empty rather than imputed, and setup time is recorded separately from run time.

\paragraph{Faithfulness over convenience.} When a paper's protocol and a convenient default disagree, the framework follows the paper and documents the difference. For example, GDM weights are loaded with the attention direction of the released model, and DNE\_MF ranks once, as in the paper's dismantling experiments~\cite{Wu2025DNE}. Results of benchmark-only refinements, such as adjacent-swap reordering for MIND and TAD, are reported separately from the main comparisons (\S\ref{sec:validation}).

\paragraph{Engineering.} The repository contains \ntests test functions, 15 tutorials, API documentation and a method guide that records each deviation from a source paper. The tests run offline. Every release is installed and tested on Python 3.10--3.13, with and without the learning tier, and a pinned environment is used for the benchmarks (\S\ref{sec:repro}).

\section{Validation Against the Literature}
\label{sec:validation}

A library of reimplementations is useful for comparison only if its implementations behave like the published methods. \lib treats this as a testable claim. Each selector is checked at two levels, and every outcome is kept as data in the repository.

\subsection{Small-graph objective checks}
Every public selector has a fixed check on a small graph, such as Zachary's karate club, the Florentine families, small grids or bidirected variants. The check measures the selector's own objective: the LCC after vertex cuts, edges to a forest, surviving 2-core or 4-truss vertices, strong pairs, spectral radius, cuts that make a path unique, or the LCC after spatial cuts. Each achieved value is compared with an independent minimum and must not regress. The minima come from exhaustive search, integer programming or published lower bounds. \nexact of the \nselectors selectors reach the exact minimum on their check problem. These checks validate objectives and code paths. They do not establish published performance.

\subsection{Comparisons with published results}
For \nlitselectors selectors we run at least one published experiment with the paper's inputs, budget, stopping rule and integration convention, and compare the framework's result with the reported value. References come from different kinds of sources, which do not carry equal weight. We therefore classify each selector by its \emph{strongest} source of evidence (Table~\ref{tab:evidence}). The classification is computed from the source of the target, independently of the score.

\begin{table}[t]
\caption{Strongest evidence per selector and the passing points of each evidence type. A selector counts once, under its strongest evidence; points of a type can come from selectors counted elsewhere.}
\label{tab:evidence}
\small
\setlength{\tabcolsep}{4pt}
\begin{tabular}{@{}lrr@{}}
\toprule
Strongest comparison & Sel. & Passed \\
\midrule
Tables or released results & 28 & 206/214 \\
Authors' implementation, run by us & 5 & 46/46 \\
Estimates read from figures & 16 & 72/76 \\
Inventors' patent results & 1 & 4/6 \\
Independent implementation & 1 & 20/20 \\
Optimum certified by bound & 2 & 15/15 \\
Independent integer optimization & 1 & 14/14 \\
Author modules with local driver & 1 & 10/10 \\
Replay of local extension & 1 & 36/36 \\
Target borrowed from another method & 1 & 23/24 \\
Labels, author stages, examples & 0 & 28/28 \\
\midrule
Total & 57 & 474/489 \\
\bottomrule
\end{tabular}
\end{table}

\paragraph{Tolerance policy.} Tolerances are one-sided: a smaller removal set, area or residual always passes. They are fixed per experiment before measurement. Typical values are 2 percentage points for removal fractions, 3\% relative for areas, 0.02 absolute for robustness scores, and exact agreement for optima and labels. Each comparison counts one method, one dataset and one operating point.

\paragraph{Results.} \nlitpass of \nlitpoints published measurements meet their tolerance, and \nlitallmet of the \nlitselectors selectors meet every target. Including indirect evidence (author-code stages, worked examples, labels and borrowed targets), \nallpass of \nallpoints comparisons pass. Table~\ref{tab:highlights} lists representative cases. In several, the framework matches the reported numbers to the displayed precision. For example, LGD-NA matches all three areas of Adler et al.~\cite{Adler2026} to four decimals. TAD matches 48{,}334 of 48{,}646 GSCC sizes across 15 complete released curves~\cite{Liu2026}. With the released FINDER weights, the framework matches Table~5 of Tian et al.~\cite{Tian2026} on all four graphs.

\begin{table*}[t]
\caption{Representative comparisons with published results. ``Met'' counts points within the stated one-sided tolerance.}
\label{tab:highlights}
\small
\setlength{\tabcolsep}{3pt}
\begin{tabular}{@{}>{\raggedright}p{0.36\textwidth}>{\raggedright\arraybackslash}p{0.44\textwidth}rr@{}}
\toprule
Selector (source) & Measure & Tol. & Met \\
\midrule
MIND~\cite{Tian2026} & AdaptiveDegree/MIND AUC, 14 graphs & 3\% & 14/14 \\
TAD~\cite{Liu2026} & GSCC fraction, 14 directed graphs, 4 budgets & 2 pp & 55/56 \\
TAD~\cite{Liu2026} & Full-curve GSCC area, 15 graphs & 3\% & 15/15 \\
LGD-NA~\cite{Adler2026} & Simpson LCC area, 3 rules & 3\% & 3/3 \\
FINDER~\cite{Fan2020} & Released checkpoint, AUC ratio, 4 graphs & 3\% & 4/4 \\
GND, DomiRank, DCRS, SPR, NIRM, Degree, Betweenness~\cite{Ren2019,Engsig2024ND10,Zhang2023ND7,Zhou2026ND29,Zhang2022ND6} & Removal fraction to 1\% LCC, FilmTrust and Figeys & 2 pp & 14/14 \\
CoreHD, CI, MinSum~\cite{Zdeborova2016,Braunstein2016} & Removal fraction on Grid & 2 pp & 4/4 \\
NetShield~\cite{Tong2010} & Spectral radius vs.\ TIGER~\cite{TIGER2021} & none & 20/20 \\
PATHATTACK (4)~\cite{Miller2023ND65} & Cut cost vs.\ authors' code & none & 40/40 \\
CoreGDM~\cite{Grassia2023ND21} & Full removal sequence, 10 graphs & same & 10/10 \\
DNE\_MF~\cite{Wu2025DNE} & Received information, 3 times & 0.02 & 3/3 \\
WeakNeighbor~\cite{Schmidt2019ND4} & $k$-core emptying fraction & 0.02 & 15/15 \\
\bottomrule
\end{tabular}
\end{table*}

\subsection{Remaining differences}
\label{sec:gaps}
The \nlitgaps comparisons in which the framework's result falls outside the tolerance are kept in the totals and listed with a diagnosis (Table~\ref{tab:gaps}). For each one we checked the algorithmic steps against the paper or the released code. The checks use independent tests, for example replaying the authors' released GAT, enumerating Shapley contributions or recomputing cavity messages. We did not change data, training budgets, parameters or thresholds to close a difference. Three situations recur, none of which indicates a problem with the source papers:
\begin{itemize}
  \item \textbf{Single operating points.} For TAD, the framework matches 55 of 56 budget points; at one point on a 50-vertex network it leaves four vertices in the GSCC instead of two, a difference we have not resolved. For BPDH on Email, our copy of the graph has 1{,}133 vertices instead of the 1{,}134 listed, and we compare against one of the two reported stopping fractions.
  \item \textbf{Model choice.} With a single fixed GDM checkpoint, four of eight ratios meet the reference. Choosing the best of the 70 released checkpoints for each test graph would reach 8/8, but it would select models on test outcomes, so we report the fixed checkpoint.
  \item \textbf{Experimental settings.} For Girvan--Newman, acquaintance immunization and AMH, our graph generation, degree cutoffs or search budget may differ from the original setup. Our choices are documented, and changing them is a diagnostic that does not enter the totals. For example, doubling the MHRL search budget meets the Jazz target but stays excluded.
\end{itemize}
A machine-readable list records each difference together with its dataset, metric, reference and observed value. The automated comparison fails on any new or larger difference.

\begin{table}[t]
\caption{The \nlitgaps comparisons in which the framework's result lies outside the tolerance (framework vs.\ reported value). Lower is better unless noted.}
\label{tab:gaps}
\small
\setlength{\tabcolsep}{3pt}
\begin{tabular}{@{}p{0.25\columnwidth}p{0.32\columnwidth}p{0.36\columnwidth}@{}}
\toprule
Method, data & Framework / reported & Notes \\
\midrule
GDM, 4 graphs & AUC ratio (MIND=100) 109.9--122.2 / 103.0--113.8 & Inference matches the released model; one fixed checkpoint \\
ShapleyCoreCut, Karate & 3-core survivors 16, 15 / 12, 6 & Contributions verified; single top-$b$ selection \\
TAD, Language & GSCC 4 / 2 vertices & One of 56 budget points; unresolved \\
MHRL, Jazz & $R$ 0.268 / 0.246 & Operators verified; met at 2$\times$ budget (excluded) \\
AMH, Fat200 & $R$ 0.186 / 0.161 & Iteration budget instead of runtime budget \\
BPDH, Email & Edge fraction 0.831 / 0.80 & Graph has one vertex fewer; one of two reported stops \\
Acquaintance, $\gamma{=}2.2$ & Critical fraction 0.290 / 0.25 & Nomination law verified; graph size differs \\
Girvan--Newman, $z_\mathrm{out}{=}7.5$ & Accuracy 28.6\% / 32.5\% (higher better) & Step rule verified; our graph generator \\
\bottomrule
\end{tabular}
\end{table}

\subsection{Engineering for repeatable results}
\label{sec:repro}
Benchmarks run in a pinned software environment with single-threaded linear algebra. External graphs, curves and weights are fetched from fixed revisions and verified by checksum. A regression check compares every fresh result with the committed baseline. A result that gets worse beyond floating-point roundoff fails even when it is still inside the publication tolerance. Relative areas are compared through their raw areas, so improving one method cannot hide another's regression. Learned methods also need attention to numerical determinism. In the pinned environment, all 18 archived SHEAR orders and all ten CoreGDM orders are regenerated exactly. A newer PyTorch release changed one CoreGDM tie and 15 SHEAR orders, although 16 of the 18 SHEAR scores were unchanged. For MIND we therefore accept single-precision near-ties only if every recorded choice remains a maximizer within numerical tolerance.

\paragraph{What validation does not show.} A passing comparison shows agreement at one operating point with the authors' setup. It does not show equivalence with an unreleased model or generalization to unseen networks. Some comparisons rely on reduced training budgets or graphs that were also used while refining the implementation. The method guide lists these cases per selector.

\section{Agreement with a Reference Benchmark}
\label{sec:replication}

The comparisons in \S\ref{sec:validation} each use the operating point that a source paper reports, usually on a few networks. To test the framework under one protocol across many networks, we compare it with Table~2 of the review by Artime et al.~\cite{Artime2024ND13}. That table reports results for 13 methods on about 70 real networks, obtained with the authors' own implementations: the original C and C++ programs and released models. It is therefore a natural reference for the framework's implementations.

\paragraph{Protocol.} Following the table's caption, each method removes vertices until the LCC holds at most 10\% of the vertices, and the LCC fraction is integrated with Simpson's rule. The review normalizes every row by the best of its 13 methods. Two of these, PageRank and GDM with reinsertion, are not part of the framework, so we compare ratios to adaptive degree (AD), whose implementation is checked independently in \S\ref{sec:validation}. We run AD and ten further methods on the \rnets bundled networks with at most 20{,}000 vertices (up to \rmaxN), with seed 0 and the released FINDER and GDM weights. Where a method has a size threshold, we set it as the review does: MinSum's tree-breaking and reverse-greedy limits, CoreHD's dismantling target and the reinsertion of CI and GND all use 10\% of $N$. Static betweenness is limited to 10{,}000 vertices, and each run to two hours; \rerrors runs of CI and CIDR on the two largest networks exceeded that limit. Every other run reached the target.

\begin{table}[t]
\caption{Agreement with the reference results of Artime et al.~\cite{Artime2024ND13}, Table~2, obtained with the authors' implementations. For each method and network we compare the Simpson LCC area to a 10\% LCC, divided by that of adaptive degree, with the reference ratio. Deviation $=|\ln(\text{framework}/\text{reference})|$. ``Framework lower'': share of networks where the framework's area is smaller. Reinsertion variants and MinSum use the review's 10\% size thresholds. (a)~one fixed released checkpoint.}
\label{tab:review}
\small
\setlength{\tabcolsep}{3pt}
\begin{tabular}{@{}lrrrrr@{}}
\toprule
Method & $n$ & Spearman & Median dev. & $\le$10\% & Framework lower \\
\midrule
BC & 31 & 0.99 & 0.0\% & 100\% & 32\% \\
FINDER & 37 & 0.98 & 0.1\% & 100\% & 30\% \\
MS & 37 & 0.93 & 5.4\% & 65\% & 73\% \\
MS+R & 37 & 0.93 & 4.2\% & 78\% & 35\% \\
GND & 37 & 0.88 & 10.8\% & 43\% & 16\% \\
GND+R & 37 & 0.76 & 12.6\% & 32\% & 14\% \\
GDM$^{\mathrm{a}}$ & 37 & 0.48 & 10.6\% & 43\% & 0\% \\
EI & 37 & 0.43 & 24.3\% & 16\% & 70\% \\
CoreHD+R & 37 & 0.91 & 6.2\% & 68\% & 59\% \\
CI+R & 37 & 0.65 & 8.9\% & 57\% & 32\% \\
\bottomrule
\end{tabular}
\end{table}

\begin{figure*}[t]
  \centering
  \includegraphics[width=\textwidth]{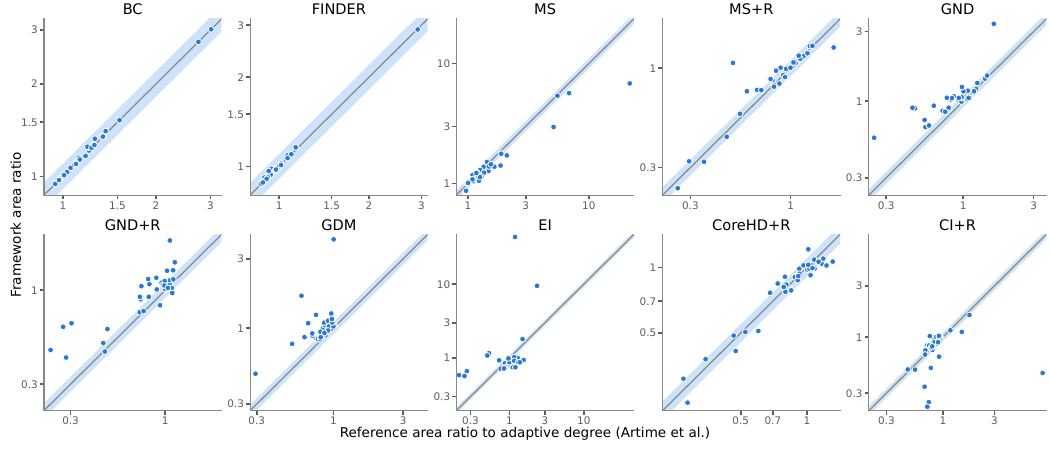}
  \caption{Framework versus reference area ratios to adaptive degree for each network (log scales). The diagonal marks agreement and the shaded band $\pm$10\%. Points below the diagonal are networks where the framework's area is smaller.}
  \label{fig:review}
\end{figure*}

\paragraph{Close agreement.} Static betweenness and FINDER with its released weights agree with the reference on every network, with median deviations of \rbcdev\% and \rfinderdev\% (Table~\ref{tab:review}, Figure~\ref{fig:review}). Both are deterministic given their definition or weights. These two columns therefore confirm that the framework's graphs, stopping rule, Simpson integration and adaptive degree baseline match the review's. MinSum is within a median of \rmsdev\% without and \rmsrdev\% with reinsertion, CoreHD within \rcorehddev\% and CI within \rcidev\%.

\paragraph{Size thresholds matter.} Our first comparison used the framework's defaults for these thresholds. These are MinSum's absolute limit of 100 vertices from its paper, ranking orders without reinsertion for CI and CoreHD, and an unbounded budget for GND with reinsertion. With those settings the median deviations were \rdefmsr\% for MinSum with reinsertion, \rdefcorehd\% for CoreHD, \rdefci\% for CI and \rdefgndr\% for GND with reinsertion, and the rank correlation for CoreHD was 0.14 instead of 0.91. The framework supports both settings. The lesson is that a single size parameter can double the apparent difference between two implementations of the same method, so it must be matched before results are compared.

\paragraph{Remaining differences.} Three methods still differ systematically from the reference.
\begin{itemize}
  \item \textbf{GDM.} With one fixed released checkpoint, the framework's area is larger on every network (median \rgdmdev\%). The release contains 70 models, and \S\ref{sec:gaps} shows that the choice among them changes the result; we did not determine which model the review used.
  \item \textbf{GND.} The framework's area is larger on \rgndworse\% of the networks (median \rgnddev\%). We trace this below.
  \item \textbf{Explosive immunization.} The framework's area is smaller on \reibetter\% of the networks (median deviation \reidev\%), consistent with the comparison against Tian et al.\ in \S\ref{sec:validation}. We have not yet identified the cause.
\end{itemize}

\paragraph{Tracing the GND difference.} The framework implements GND from the pseudocode in the supplement of Ren et al.~\cite{Ren2019}, which removes the whole vertex cover after each spectral cut. The authors' released implementation adds a refinement to this removal step. Within each cover, it takes vertices in order of current degree and removes a vertex only if it still lies in the giant component, so cover vertices that earlier removals have already separated are kept. It also uses a fixed number of power-iteration steps, where the framework iterates to a tolerance. We added each refinement to the framework's GND in turn and reran the \rgndfixn networks. The fixed iteration count alone lowers the median deviation from \rgnddev\% to \rgndpowdev\%. The removal refinement alone lowers it to \rgndfixdev\% and removes the systematic difference (median signed deviation \rgndfixsigned\% instead of \rgnddev\%). With reinsertion, the refinement lowers the deviation from \rgndrdev\% to \rgndrfixdev\%. The difference therefore comes from the removal step, not from the spectral partitioning, and we plan to offer the refinement as an option.

\paragraph{Why small differences matter.} Differences of this size are enough to reorder methods. On each network we rank the methods by the framework's areas and by the reference areas. Excluding GDM, whose model choice is unknown, the median Kendall $\tau$ between the two rankings of ten methods is \rtaumatched. A comparison of dismantling methods therefore depends on implementation details and settings, and not only on the algorithms. Checking an implementation against its source, as the framework does, is what makes its comparisons interpretable.

\section{Do Conclusions Depend on the Objective?}
\label{sec:study}

The modular design makes it possible to keep the selector and removal operator fixed and to swap only the evaluators (Eq.~\eqref{eq:modules}), so the same removal set can be scored under several objectives at once. We use this to ask a question that LCC-only benchmarks cannot answer: does the ranking of dismantling methods change with the objective, the budget, the edge direction or the removed element? We study vertex removal on undirected graphs (\S\ref{sec:xobj}), directed graphs (\S\ref{sec:directed}) and edge removal (\S\ref{sec:edges}), and we close with runtime and memory (\S\ref{sec:scale}).

\subsection{Vertex Removal Across Objectives and Budgets}
\label{sec:xobj}

\paragraph{Setup.} We use the \xnets review networks~\cite{Artime2024ND13} with at most 5{,}000 vertices, treated as simple undirected graphs. We run \xmethods selectors without per-graph training. Sixteen are deterministic, including GDM and FINDER with their released weights. Four are stochastic (CoreHD, MinSum, CommunityBridge, acquaintance immunization) and run with seeds 0--2, and random removal runs with ten seeds. Seeds are averaged before ranking. Every method removes $k=\lceil bN\rceil$ vertices for budgets $b\in\{1,5,10,20\}\%$. We score the residual graph by the LCC fraction, the fraction of connected pairs, the 2-core size, the global efficiency and the adjacency spectral radius $\lambda_1$, and the returned order by its LCC area. Lower is better for all six objectives. A few selectors stop once their own objective is met, for example an empty 2-core. In those \xcompleted of \xruns runs, mostly APTA at the 20\% budget, we complete the budget with adaptive degree on the residual graph. Methods are ranked per network, with ties averaged. We test rank differences with the Friedman test and the Nemenyi critical difference (CD $=\xcd$ ranks at $\alpha=0.05$ for 21 methods on 25 networks)~\cite{Demsar2006}. Intervals for Kendall's $\tau$ come from 2{,}000 bootstrap resamples of networks. No run failed.

\begin{figure}[t]
  \centering
  \includegraphics[width=\columnwidth]{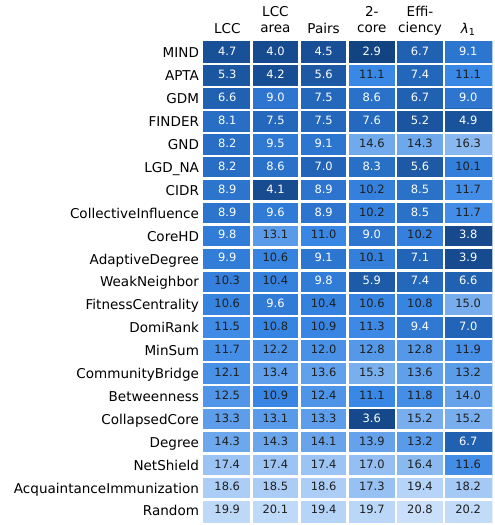}
  \caption{Mean rank (1 = best, darker) of each selector over \xnets networks at a 10\% vertex budget, under six objectives. Rows are sorted by LCC rank; $\lambda_1$ is the spectral radius. Stochastic selectors are averaged over 3 seeds and random removal over 10. Other budgets are in Appendix~\ref{app:ranks}.}
  \label{fig:ranks}
\end{figure}

\begin{table*}[t]
\caption{Kendall's $\tau$ between the LCC ranking and the ranking under each other objective, averaged over networks, by vertex budget. Brackets: 95\% bootstrap interval over networks.}
\label{tab:taubudget}
\small
\setlength{\tabcolsep}{3pt}
\begin{tabular}{@{}lcccc@{}}
\toprule
Objective & 1\% & 5\% & 10\% & 20\% \\
\midrule
LCC area & 0.83 \scriptsize[0.79, 0.87] & 0.76 \scriptsize[0.71, 0.82] & 0.70 \scriptsize[0.64, 0.76] & 0.57 \scriptsize[0.51, 0.64] \\
Pairs & 0.99 \scriptsize[0.98, 1.00] & 0.96 \scriptsize[0.94, 0.98] & 0.90 \scriptsize[0.86, 0.93] & 0.85 \scriptsize[0.81, 0.89] \\
2-core & 0.46 \scriptsize[0.34, 0.57] & 0.43 \scriptsize[0.35, 0.51] & 0.45 \scriptsize[0.38, 0.53] & 0.46 \scriptsize[0.39, 0.53] \\
Efficiency & 0.64 \scriptsize[0.52, 0.75] & 0.60 \scriptsize[0.50, 0.70] & 0.66 \scriptsize[0.56, 0.73] & 0.66 \scriptsize[0.58, 0.73] \\
$\lambda_1$ & -0.10 \scriptsize[-0.19, -0.01] & 0.03 \scriptsize[-0.08, 0.15] & 0.20 \scriptsize[0.08, 0.31] & 0.39 \scriptsize[0.25, 0.53] \\
\bottomrule
\end{tabular}
\end{table*}

\begin{table*}[t]
\caption{Best mean rank per objective and budget. In brackets, the number of methods whose mean rank lies within the Nemenyi critical difference of the best ($\alpha=0.05$). Friedman tests reject equal ranks in every cell ($p<10^{-30}$).}
\label{tab:best}
\small
\setlength{\tabcolsep}{2.5pt}
\begin{tabular}{@{}lllll@{}}
\toprule
Objective & 1\% & 5\% & 10\% & 20\% \\
\midrule
LCC & APTA (5) & APTA (9) & MIND (12) & MIND (13) \\
LCC area & APTA (4) & APTA (6) & MIND (9) & CIDR (9) \\
Pairs & APTA (5) & APTA (8) & MIND (11) & MIND (10) \\
2-core & CollapsedCore (4) & CollapsedCore (4) & MIND (7) & MIND (8) \\
Efficiency & APTA (8) & FINDER (12) & FINDER (12) & AdaptiveDegree (8) \\
$\lambda_1$ & CoreHD (9) & AdaptiveDegree (11) & CoreHD (8) & CoreHD (6) \\
\bottomrule
\end{tabular}
\end{table*}

\paragraph{Only the connectivity objectives agree.} At a 10\% budget the LCC and connected-pair rankings nearly coincide ($\tau=\xtaupairs$). Agreement with the 2-core ranking is \xtaucore, and agreement with the spectral-radius ranking only \xtaulambda (Table~\ref{tab:taubudget}, Figure~\ref{fig:ranks}). The six objectives name \xwinnersmean different winners per network on average and as many as \xwinnersmax. These differences are significant: the Friedman test rejects equal ranks for every objective and budget ($p<10^{-30}$). The best method under one objective is often far outside the group that the critical difference cannot separate from the best under another (Table~\ref{tab:best}).

\paragraph{The budget changes the answer.} Agreement between objectives depends on the budget, and not in one direction. The LCC and $\lambda_1$ rankings are unrelated or slightly opposed at 1\% ($\tau=-0.10$, interval $[-0.19,-0.01]$) and become moderately aligned at 20\% ($0.39$). The opposite holds for the set and the sequence: the LCC ranking agrees with the LCC-area ranking at 1\% ($0.83$) but much less at 20\% ($0.57$). The winners shift too. APTA is the best by LCC at 1\% and 5\%, and MIND~\cite{Tian2026} at 10\% and 20\%. CIDR's reinsertion-based ordering wins the LCC area at 20\%, although CIDR and collective influence select identical sets.

\paragraph{Specialists win their own objective, at their own operating point.} CollapsedCore~\cite{Zhang2017ND1}, which targets the 2-core, ranks 17th of 21 by LCC at 10\% but second by 2-core size, and it is the best 2-core method at 1\% and 5\%. A benchmark that scores only the LCC would call it weak. NetShield~\cite{Tong2010} minimizes the spectral radius, and its result is no worse than TIGER's at 1, 2, 5 and 10 cuts (\S\ref{sec:validation}). Its mean $\lambda_1$ rank, however, deteriorates with the budget, from 5.6 at 1\% to 9.1, 11.6 and 13.2. Its first-order eigen-drop estimate, computed once on the intact graph, presumably loses accuracy as more vertices are removed. Conversely, GND~\cite{Ren2019} improves by LCC as the budget grows (mean rank 11.5 at 1\% to 7.4 at 20\%), but it is among the worst by $\lambda_1$ at every budget and by efficiency up to 10\%.

\paragraph{Larger networks.} To check that these patterns are not an artifact of small graphs, we repeat the 10\% budget on the 12 review networks with 5{,}000 to 20{,}000 vertices. We omit betweenness and CommunityBridge, the two slowest selectors, and limit runs to one hour. CI and CIDR exceeded the limit on the web-webbase-2001 network, which leaves \lnets complete networks (\lminN--\lmaxN vertices). Agreement remains high only between the connectivity objectives: $\tau$ is \ltaupairs between LCC and pairs, \ltaucore between LCC and 2-core and \ltaulambda between LCC and $\lambda_1$. CollapsedCore and WeakNeighbor are again the two best methods by 2-core size and in the bottom half by LCC.

\subsection{Directed Networks: What Symmetrization Hides}
\label{sec:directed}

\paragraph{Setup.} Benchmarks that accept only undirected graphs symmetrize directed inputs~\cite{Hu2026Topology}, and they then score removals by the LCC of the symmetrized graph. We test what this hides on the \dnets directed networks released with TAD~\cite{Liu2026}, which range from 24 to 23{,}166 vertices. The four directed selectors (TAD, StrongPairGreedy, DNE\_MF and exact DNE) receive the directed graph. Eleven undirected selectors, including MIND, GDM and FINDER with released weights, receive the symmetrized graph, as they would in such a benchmark. We score every removal set on the \emph{directed} graph by the GSCC fraction and the fraction of mutually reachable pairs, and on the symmetrized graph by its LCC. Budgets are 5\%, 10\% and 25\% of the vertices. StrongPairGreedy, exact DNE and DNE\_MF are limited to 500, 1{,}300 and 2{,}000 vertices because their cost grows quickly with size, and each run is limited to one hour. Because some selectors run only on part of the networks, we report normalized ranks: 0 is the best and 1 the worst among the methods that finished on a network.

\begin{table}[t]
\caption{Directed networks (14 networks of the TAD release~\cite{Liu2026}, 10\% vertex budget). Mean normalized rank (0 = best, 1 = worst) under the directed objectives and under the LCC of the symmetrized graph, which is what a benchmark that symmetrizes inputs would report. Directed selectors receive the directed graph; the others receive the symmetrized graph. StrongPairGreedy, exact DNE and DNE\_MF ran on networks up to 500, 1{,}300 and 2{,}000 vertices; CI did not run on the largest network.}
\label{tab:directed}
\small
\setlength{\tabcolsep}{4pt}
\begin{tabular}{@{}lrrr@{}}
\toprule
Selector & GSCC & Strong pairs & Sym.\ LCC \\
\midrule
StrongPairGreedy$^{\mathrm{D}}$ & 0.02 & 0.01 & 0.63 \\
TAD$^{\mathrm{D}}$ & 0.23 & 0.23 & 0.81 \\
FINDER & 0.42 & 0.40 & 0.31 \\
GDM & 0.45 & 0.44 & 0.25 \\
AdaptiveDegree & 0.47 & 0.45 & 0.52 \\
DNE$^{\mathrm{D}}$ & 0.50 & 0.53 & 0.62 \\
CoreHD & 0.51 & 0.50 & 0.72 \\
DNE\_MF$^{\mathrm{D}}$ & 0.51 & 0.55 & 0.56 \\
Betweenness & 0.55 & 0.54 & 0.35 \\
Degree & 0.56 & 0.59 & 0.59 \\
LGD\_NA & 0.57 & 0.59 & 0.51 \\
CollectiveInfluence & 0.57 & 0.57 & 0.56 \\
DomiRank & 0.61 & 0.59 & 0.45 \\
MIND & 0.63 & 0.61 & 0.13 \\
GND & 0.75 & 0.76 & 0.59 \\
\bottomrule
\end{tabular}
\end{table}

\paragraph{Results.} Symmetrized scoring reverses the ranking of the methods. The GSCC ranking and the symmetrized-LCC ranking are negatively correlated at every budget (mean $\tau=\dtaufive$, \dtauten and \dtautwentyfive at 5\%, 10\% and 25\%). A directed selector wins the GSCC objective on \dwinfive\%, \dwinten\% and \dwintwentyfive\% of the networks. At 10\% (Table~\ref{tab:directed}), TAD is second by GSCC (normalized rank \dtadgsccten) but last of 15 by symmetrized LCC (\dtadsymten). MIND shows the mirror image: it is first by symmetrized LCC (\dmindsymten) but 14th by GSCC (\dmindgsccten). A benchmark that symmetrizes its inputs would therefore recommend MIND over TAD for directed networks, whereas the directed objective says the opposite. StrongPairGreedy, which minimizes mutually reachable pairs directly~\cite{Paudel2018ND46}, is the best by both directed objectives on the small networks where it runs, yet it is in the bottom third by symmetrized LCC. Exact DNE and its mean-field approximation, which target information flow rather than connectivity~\cite{Wu2025DNE}, are mid-table on all three objectives. On three small networks StrongPairGreedy removed all strong pairs before exhausting the 10\% budget, and we completed those runs by total degree.

\subsection{Edge Removal}
\label{sec:edges}

\paragraph{Setup.} We run the eight edge selectors that need no protected path or coordinates, together with ten random edge orders, on the \enets review networks with at most 1{,}000 vertices. Budgets are 2\%, 5\% and 10\% of the edges, each run is limited to 15 minutes, and SHEAR uses its first bundled checkpoint. We score the residual graph by its LCC, connected pairs, 2-core size, cycle rank (independent cycles left, relative to the intact graph) and global efficiency. Ranks are normalized as in \S\ref{sec:directed}. BPDH needed 645 and 710 seconds for a 2\% budget on the two 128-vertex food webs, so we run it at 5\% only; it finishes on 4 of the 12 networks within the limit, and we count the unfinished runs (Table~\ref{tab:edges}).

\begin{table}[t]
\caption{Edge removal at a 5\% edge budget on 12 networks with at most 1{,}000 vertices. Mean normalized rank (0 = best) among the methods that finished within 15 minutes; DNF counts unfinished runs over all budgets. Cycles: cycle rank relative to the intact graph.}
\label{tab:edges}
\small
\setlength{\tabcolsep}{3pt}
\begin{tabular}{@{}lrrrrrr@{}}
\toprule
Selector & LCC & Pairs & 2-core & Cycles & Effic. & DNF \\
\midrule
GirvanNewman & 0.01 & 0.00 & 0.40 & 0.85 & 0.00 & 0/36 \\
ShapleyCoreCut & 0.31 & 0.31 & 0.27 & 0.85 & 0.40 & 0/36 \\
SHEAR & 0.33 & 0.33 & 0.42 & 0.84 & 0.46 & 0/36 \\
LaplacianEdgeDismantling & 0.34 & 0.35 & 0.78 & 0.45 & 0.31 & 0/36 \\
Random & 0.62 & 0.62 & 0.73 & 0.49 & 0.78 & 0/360 \\
CEP & 0.66 & 0.66 & 0.88 & 0.29 & 0.53 & 0/36 \\
BPDH & 0.72 & 0.72 & 0.98 & 0.28 & 0.41 & 10/17 \\
GreedyCoreCut & 0.80 & 0.80 & 0.13 & 0.17 & 0.61 & 0/36 \\
BPDHAccurate & 0.85 & 0.85 & 0.22 & 0.14 & 0.95 & 0/36 \\
\bottomrule
\end{tabular}
\end{table}

\paragraph{Results.} Among edge objectives, the disagreement between objectives is stronger than among vertex objectives. The LCC and pair rankings coincide ($\tau=\etaupairs$). The LCC ranking, however, is unrelated to the 2-core ranking ($\tau=\etaucore$) and \emph{anti}-correlated with the cycle-rank ranking ($\tau=\etaucycle$). Girvan--Newman, which recomputes edge betweenness after every cut, fragments the graph fastest, and it and SHEAR remove the fewest cycles. GreedyCoreCut and BPDHAccurate, which target the $k$-core and the forest~\cite{Zhu2018ND49,Peng2024}, are the best by 2-core size and cycle rank but worse than random edge removal by LCC. ShapleyCoreCut~\cite{Medya2020ND50}, also a core method, does well on both the LCC and the 2-core but poorly on cycles. CEP~\cite{Wu2026}, which targets a 1\% LCC through community cuts, is also no better than random at these short budgets, presumably because its first cuts separate communities before they shrink the largest one. As for vertices, a ranking of edge methods is meaningful only together with its objective and budget.

\subsection{Runtime and Memory}
\label{sec:scale}

\paragraph{Setup.} We time \smethods vertex selectors on Barab\'asi--Albert graphs ($m=3$) and Erd\H{o}s--R\'enyi graphs ($\langle k\rangle=6$) with $N\in\{10^3,3\cdot10^3,10^4,3\cdot10^4,10^5\}$, at a 1\% budget. Each run uses a fresh process, one CPU thread and a 15-minute limit, and larger sizes are skipped after a timeout. We report selection time separately from construction, which includes loading checkpoints. The machine was shared with other workloads during these runs, so absolute times are upper bounds. The empirical exponents $\alpha$ in time $\propto N^\alpha$ are more robust to this.

\begin{table}[t]
\caption{Selection time (seconds) for a 1\% vertex budget on Barab\'asi--Albert graphs ($m=3$) and the empirical exponent $\alpha$ of time $\propto N^\alpha$, fitted for $N\ge 3{,}000$ on BA and on Erd\H{o}s--R\'enyi graphs ($\langle k\rangle=6$). --: exceeded 15 minutes. RSS: peak resident memory of the process, including Python and its imports. One CPU thread; the machine was shared, so absolute times are upper bounds.}
\label{tab:scale}
\small
\setlength{\tabcolsep}{3pt}
\begin{tabular}{@{}lrrrrr@{}}
\toprule
Selector & $10^4$ & $10^5$ & $\alpha_{\mathrm{BA}}$ & $\alpha_{\mathrm{ER}}$ & RSS (MB) \\
\midrule
Degree & 0.009 & 0.077 & 1.06 & 0.88 & 291 \\
AcquaintanceImmunization & 0.111 & 1.4 & 1.32 & 1.30 & 250 \\
NetShield & 0.153 & 3.0 & 1.07 & 0.90 & 349 \\
FitnessCentrality & 0.361 & 2.6 & 0.66 & 0.75 & 374 \\
LGD\_NA & 0.415 & 13.5 & 1.51 & 1.56 & 387 \\
APTA & 0.469 & 6.7 & 1.31 & 2.15 & 362 \\
AdaptiveDegree & 0.625 & 53.0 & 1.86 & 1.89 & 344 \\
WeakNeighbor & 0.977 & 14.8 & 1.23 & 1.16 & 395 \\
CoreHD & 1.5 & 107 & 1.44 & 1.73 & 322 \\
GND & 2.1 & 125 & 1.54 & 1.63 & 467 \\
CollapsedCore & 3.5 & 297 & 1.99 & 1.89 & 367 \\
GDM & 3.9 & 226 & 1.82 & 2.00 & 1001 \\
FINDER & 3.9 & 40.2 & 1.29 & 1.40 & 559 \\
MIND & 29.6 & -- & 1.77 & 2.06 & 548 \\
MinSum & 71.5 & 805 & 1.08 & 1.06 & 3258 \\
CollectiveInfluence & 84.2 & -- & 1.90 & 2.03 & 243 \\
CIDR & 94.8 & -- & 2.12 & 2.08 & 200 \\
DomiRank & 122 & -- & 3.06 & 2.99 & 561 \\
Betweenness & 820 & -- & 1.96 & 2.12 & 201 \\
CommunityBridge & -- & -- & -- & 2.43 & 189 \\
\bottomrule
\end{tabular}
\end{table}

\paragraph{Results.} \sfinished of the \smethods selectors finish on the $10^5$-vertex BA graph, and \sunder of them in under a minute (Table~\ref{tab:scale}). Static degree, spectral and fitness rankings scale about linearly. Because the budget is a fixed fraction, an adaptive selector that recomputes a linear-time score after each cut scales quadratically, and AdaptiveDegree, CollapsedCore, CI and CIDR show $\alpha\approx 2$. LGD-NA, CoreHD and GND are in between ($\alpha\approx1.4$--$1.7$). MinSum scales linearly but with a large constant, and it has the largest memory footprint, about 3.3\,GB at $10^5$ vertices, presumably because it stores time-indexed cavity messages for every edge. Static betweenness ($\alpha\approx2$, about 14 minutes at $10^4$) and CommunityBridge are the slowest. DomiRank exposes an implementation issue: it solves $(I+\sigma A)x=\sigma A\mathbf{1}$ with a sparse direct solver, whose cost grows roughly as $N^3$ on these expander-like random graphs, presumably through fill-in. On the near-planar power grid with 4{,}941 vertices the same call takes 0.03\,s. An iterative solver would remove this gap, and we report it as a known issue. Among learned methods, FINDER's batched inference scales best ($\alpha\approx1.3$). MIND exceeds the limit at $10^5$ vertices.

\section{Related Work}
\label{sec:related}

\paragraph{Dismantling methods and comparative studies.} Surveys and comparative studies of ND include Wandelt et al.~\cite{Wandelt2018ND14}, who compare 13 mostly classical methods on 12 synthetic network models and 20 real networks with Schneider robustness and runtime, and the review by Artime et al.~\cite{Artime2024ND13}, who compare 13 methods on about 70 networks at a 10\% LCC target and release their code and networks. The 69 networks bundled with \lib come from that review. Method papers often run larger, method-specific comparisons. For example, LGD-NA compares 17 methods on more than a thousand networks~\cite{Adler2026}. Their baselines and protocols, however, are tailored to the method being proposed.

\paragraph{Benchmarks.} NetBreaker~\cite{NetBreaker2026} is the most extensive benchmark to date. It covers 30 methods, 12 of them learned, on 185 networks with up to 1.69 million nodes. It converts each method's output into a node removal sequence and records completion under runtime and memory limits. Hu et al.~\cite{Hu2026Topology} pair a taxonomy and tutorial with a library that exposes 22 methods through a single function. Both restrict the problem to node removal on simple undirected graphs, and Hu et al.\ symmetrize directed inputs. They are complementary to this work. NetBreaker achieves fidelity by running original code in separate environments and measures progress at scale. \lib achieves fidelity by checking reimplementations in one environment against published numbers, and it covers the problem variants of \S\ref{sec:problem}. The same concern for comparable evaluation motivated fair-evaluation studies in graph learning, which compare reruns against published numbers~\cite{Errica2020}, and standardized benchmarks such as OGB~\cite{OGB2020}.

\paragraph{Network software.} General-purpose libraries such as NetworkX~\cite{NetworkX2008}, igraph~\cite{igraph2006} and NetworKit~\cite{NetworKit2016} provide centralities, cores and components, but no dismantling methods or protocols. TIGER~\cite{TIGER2021} is the closest library in spirit. It collects robustness measures, attacks, defenses and spreading simulations, and its NetShield implementation serves as an independent reference in our validation. Its attacks are centrality-based, however, and it does not cover the message-passing, spectral, spatial or learned ND methods. networkx-robustness~\cite{nxrobustness2023} simulates random and centrality-based attacks. Domain libraries built with the same component philosophy include NDlib for diffusion~\cite{NDlib2018}, CDlib for community discovery~\cite{CDlib2019}, Little Ball of Fur for sampling~\cite{LBoF2020}, Karate Club for unsupervised graph learning~\cite{KarateClub2020} and XGI for higher-order networks~\cite{XGI2023}. Table~\ref{tab:software} summarizes the comparison.

\begin{table}[t]
\caption{Scope of ND software. \#: dismantling or attack methods. Edge, Dir., Obj.: edge removal, directed reachability and non-LCC objectives. Fidelity: how agreement with the source methods is established, as described in each work (--: not described).}
\label{tab:software}
\footnotesize
\setlength{\tabcolsep}{2pt}
\begin{tabular}{@{}lrccccl@{}}
\toprule
Software & \# & Edge & Dir. & Obj. & Learned & Fidelity \\
\midrule
networkx-robustness~\cite{nxrobustness2023} & 5 & -- & -- & -- & -- & -- \\
TIGER~\cite{TIGER2021} & 17 & \checkmark & -- & \checkmark & -- & -- \\
Artime et al.~\cite{Artime2024ND13} & 13 & -- & -- & -- & \checkmark & -- \\
Hu et al.~\cite{Hu2026Topology} & 22 & -- & -- & -- & \checkmark & partial reimpl. \\
NetBreaker~\cite{NetBreaker2026} & 30 & -- & -- & -- & \checkmark & original code \\
\lib (ours) & 57 & \checkmark & \checkmark & \checkmark & \checkmark & published values \\
\bottomrule
\end{tabular}
\end{table}

\section{Limitations and Conclusion}
\label{sec:conclusion}

\paragraph{Limitations.} \lib builds on NetworkX and inherits its constant factors. Most heuristics select within seconds on graphs with $10^5$ vertices (\S\ref{sec:scale}), but the framework is not designed for graphs with millions of vertices. NetBreaker~\cite{NetBreaker2026} is the better tool for that regime. Learned methods run on CPU. Several are validated only for inference with released weights, and a few rely on reduced training budgets. Some validation targets are read from figures and carry estimation error. The comparison with the reference benchmark identified differences in the framework. For GND we traced the difference to a refinement of the removal step in the authors' implementation (\S\ref{sec:replication}). The difference for explosive immunization is not yet explained. Our studies use networks with at most 20{,}000 vertices (23{,}166 for one directed network), fixed default parameters and no per-network tuning. For selectors that stop early because their own objective is met, we completed the budget with adaptive degree. This affects 75 of 3{,}800 vertex runs, mostly APTA at the largest budget. Finally, the reference comparison uses ratios to adaptive degree, so an error common to all methods would cancel. The independent checks of adaptive degree in \S\ref{sec:validation} make this unlikely.

\paragraph{Conclusion.} The ND literature has grown into a family of related problems, and its methods are hard to compare because they are released in incompatible forms and evaluated with different conventions. \lib brings \nselectors selectors covering these variants into one Python interface. It evaluates each selector under the objective and summary statistic of its source paper, and it checks the implementations against published numbers with a reviewable, executable suite. Two empirical lessons follow. First, implementation and protocol fidelity matter. Even under an identical protocol, small implementation differences can reorder a leaderboard, and a single mismatched size threshold can double the apparent difference between two implementations. A benchmark therefore needs evidence that its implementations and settings match their sources. Second, objective fidelity matters: which method is best depends on the objective, the budget, the edge direction and whether sets or sequences are scored. We therefore recommend that ND studies state the objective, the budget and the set-or-sequence convention, and report at least one objective other than the LCC. We plan to close the reported differences, to add multiplex and temporal variants, and to accept community contributions together with their own published-value checks.

\paragraph{Availability.} Code (MIT): \repourl. Package: \pypiurl. Version \libversion\ was used for this paper. The data and raw results of \S\ref{sec:replication} and \S\ref{sec:study} are included as ancillary files.

\bibliographystyle{ACM-Reference-Format}
\bibliography{references}

\appendix
\begin{figure*}[t]
  \centering
  \begin{subfigure}{0.29\textwidth}\includegraphics[width=\linewidth]{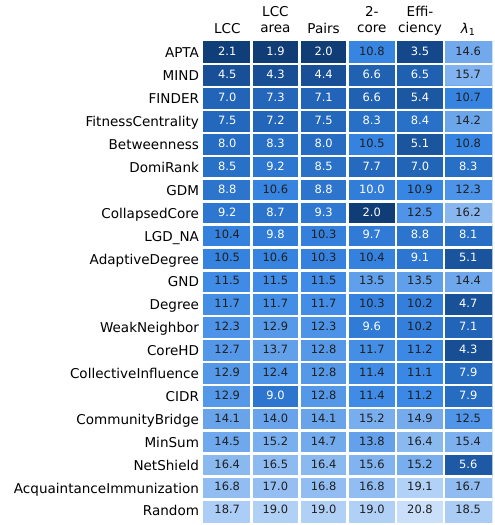}\caption{1\% budget}\end{subfigure}\hfill
  \begin{subfigure}{0.29\textwidth}\includegraphics[width=\linewidth]{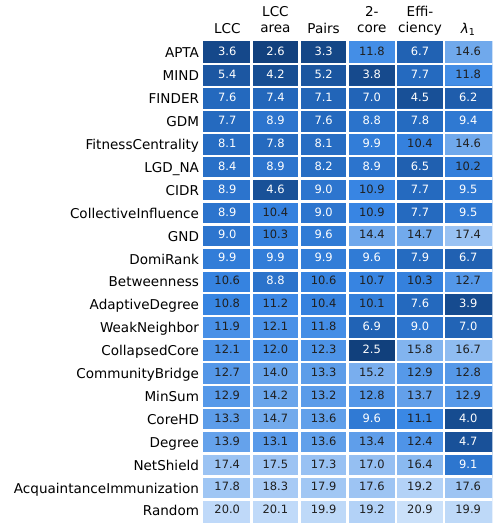}\caption{5\% budget}\end{subfigure}\hfill
  \begin{subfigure}{0.29\textwidth}\includegraphics[width=\linewidth]{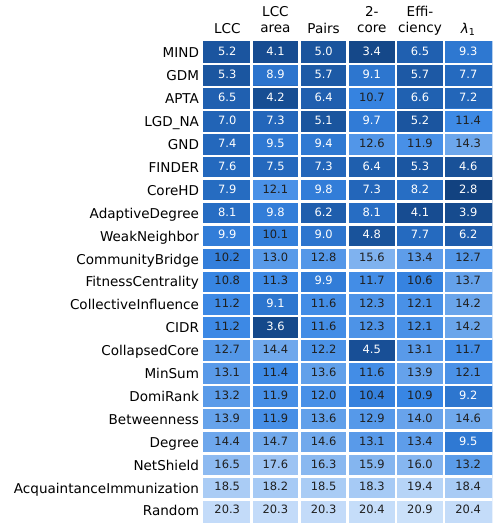}\caption{20\% budget}\end{subfigure}
  \caption{Mean rank (1 = best, darker) over \xnets networks at the other vertex budgets. Rows are sorted by LCC rank within each panel.}
  \label{fig:ranksall}
\end{figure*}

\section{Mean Ranks at Other Budgets}
\label{app:ranks}

Figure~\ref{fig:ranksall} repeats Figure~\ref{fig:ranks} for the 1\%, 5\% and 20\% vertex budgets of \S\ref{sec:xobj}.

\end{document}